\documentclass[aps,prb,reprint,showkeys,superscriptaddress]{revtex4-1}
\usepackage{amscd}
\usepackage{amsmath}
\usepackage{amssymb}
\usepackage{amsfonts}
\usepackage{mathrsfs}
\usepackage{physics}
\usepackage{siunitx}
\usepackage{upgreek}
\usepackage{bm}
\usepackage{array}
\usepackage{xcolor}
\usepackage{booktabs}

\usepackage[version=4]{mhchem}

\usepackage{mleftright}
\usepackage{wrapfig}
\usepackage{booktabs}
\usepackage{xcolor}
\usepackage{microtype}
\usepackage{enumitem}
\usepackage[normalem]{ulem}

\usepackage{graphicx}
\usepackage{tabularx}
\usepackage{subcaption}
\usepackage{dcolumn}
\usepackage{multirow}
\allowdisplaybreaks

\usepackage{tikz}
\usetikzlibrary{arrows.meta,positioning,shapes.misc,arrows}

\usepackage[utf8]{inputenc}
\usepackage[T1]{fontenc}

\AtBeginDocument{\nocite{achemso-control}}

\usepackage[
	colorlinks=true,
    citecolor=blue,
    linkcolor=blue,
    filecolor=blue,      
    urlcolor=blue,	
    breaklinks=true
	]{hyperref}
\newcommand{\hH}{\hat{H}}

\usepackage{mathtools}
\newcommand{\I }{\mathrm{i}} % imaginary 
\newcommand{\UCL}{Department of Chemistry, University College London, London, WC1H 0AJ, U.K.}
\newcommand{\CAM}{Yusuf Hamied Department of Chemistry, University of Cambridge, Lensfield Road, Cambridge, CB2 1EW, U.K.}

\begin{document}	

% POTENTIAL TITLES
\title{Quantum adiabatic state preparation for double excitations}

\date{\today}
\author{Ella L. Turtle}
\affiliation{\UCL}
\author{Maria-Andreea Filip}
\affiliation{\CAM}
\author{Hugh G.~A.~Burton}
\email{h.burton@ucl.ac.uk}
\affiliation{\UCL}

\begin{abstract}
The prediction of doubly-excited configurations presents a notable challenge for electronic structure methods.
We extend the recently introduced excited adiabatic state preparation (EXASP) technique to enable the preparation of 
doubly-excited states on quantum hardware. 
Our approach exploits the fictitious coupling between the electronic degrees of freedom and an explicit 
four-level photon mode, allowing the ground and doubly-excited states to be connected by a continuous adiabatic pathway.
We illustrate this multi-photon EXASP algorithm for the preparation of the doubly-excited state in the Hubbard dimer, 
comparing exact statevector calculations and an implementation on the \texttt{ibm\_kingston} device.
Furthermore, we show that the doubly-excited state in ethene can be successfully 
prepared with sufficiently high fidelity  for subsequent quantum phase estimation.
By providing a route to prepare high-fidelity double excitations on quantum hardware, our approach lays the 
foundation for fault-tolerant quantum simulations of doubly-excited electronic configurations.
\end{abstract}

\maketitle
\raggedbottom
%\onecolumngrid

% BIG PICTURE
Double excitations play a significant role in the theoretical description of many photochemical processes, 
including the photophysics of vision,\cite{GonzalezLuque2000} singlet fission,\cite{Smith2010,Casanova2018}
and the non-radiative relaxation of polyenes.\cite{Olivucci1993,Levine2007}
These states are dominated by doubly-excited Slater determinants relative to the ground-state reference determinant
and are spectroscopically dark, with no direct absorption or emission of light.
This lack of direct coupling to light means that dark states can also exhibit longer coherence times, 
making them increasingly relevant to quantum technologies for applications in quantum memory, sensing, and controlled energy transfer. \cite{Fleischhauer2002,Zanner2022} 
However, double excitations remain difficult to probe both theoretically and experimentally, 
limiting our understanding of these states.

% CLASSICAL METHODS
Double excitations present significant challenges to traditional electronic structure theory.\cite{Loos2019}
They cannot be described using standard adiabatic time-dependent density functional theory,\cite{Maitra2004} 
while equation-of-motion coupled cluster theory requires at least triple excitations to accurately predict doubly-excited states.\cite{Watson2012,Hirata2000}
State-specific self-consistent field (SCF) methods, such as $\Delta$SCF,\cite{Tozer2000,Gilbert2008,Hait2020,Burton2021a,Burton2022} 
can describe double excitations with closed-shell character and provide a reference for correlated methods,\cite{Lee2019b,Oprea2023,Kossoski2023} 
but require independent calculations for each state of interest.
In practice, we rely on multiconfigurational methods based on the complete active space (CAS) 
approach,\cite{Roos1980,Andersson1990}
but these methods scale exponentially with the number of active electrons and orbitals.

% POTENTIAL FOR QUANTUM
The limitations of traditional quantum chemistry have motivated the design of new algorithms that exploit 
emerging quantum computation to overcome the exponential memory scaling of electronic structure theory.\cite{McArdle2020}
Quantum phase estimation (QPE) can be used to compute the exact energy of any electronic state,\cite{Kitaev1995,NielsenBook,AspuruGuzik2005} but the success of this technique requires 
an initial state with substantial overlap (fidelity) with the target state to be prepared on the quantum device.\cite{SLee2023}
Therefore, the preparation of high-fidelity initial states is of paramount importance.
Current approaches proposed for excited state preparation are primarily based on excited-state extensions of the 
variational quantum eigensolver (VQE),\cite{Peruzzo2014} 
including variational quantum deflation to enforce orthogonality to lower-lying states,\cite{Higgott2019,Chan2021,Lee2019c,Ibe2022,Shirai2023} 
the folded spectrum approach using the Hamiltonian variance,\cite{McClean2016,Santagati2018,Cadi2024}
and multi-state ensemble approaches.\cite{Nakanishi2019,Grimsley2025,Parrish2019,Yalouz2021}
However, VQE-based methods rely on a suitable parametrized \textit{ansatz},\cite{Grimsley2019,Lee2019c,Romero2019,Kandala2017,Burton2024a,Burton2024b,Cerezo2021,Tilley2022,Anand2022}
and face practical problems such as high measurement costs,
slow convergence,\cite{McClean2018} and optimization landscapes with many local minima.\cite{Grimsley2020,Boy2025}

% INTRODUCING EXASP
Adiabatic state preparation (ASP) provides an alternative  to VQE by exploiting the adiabatic theorem to 
directly evolve an easy-to-prepare eigenstate of a reference Hamiltonian into an eigenstate of the target physical Hamiltonian.\cite{Farhi2000,AspuruGuzik2005,Albash2018,Babbush2014} 
Recently, we have introduced the Excited Adiabatic State Preparation (EXASP) approach to directly prepare
excited states by introducing explicit coupling between the electrons and a fictitious photon mode.\cite{Burton2026} 
Starting in the electronic ground state coupled to a single photon, the electron--photon Hamiltonian 
is adiabatically evolved while increasing the photon frequency from zero to a finite value, 
ending in the electronic excited state coupled to the photon vacuum. 
This approach is systematically improvable by increasing the accuracy of the initial 
ground state and the total evolution time.\cite{Burton2026}
While EXASP successfully extends ASP to excited states, it is currently limited to the lowest optically bright
excited state and cannot access doubly-excited states because the coupling is restricted to a single photon.
In this letter, we generalize EXASP to allow for multi-photon excitation pathways, enabling the preparation of
dark double excitations that are challenging to predict using traditional electronic structure theory.

%%%%%%%%%%%%%%%%%%%%%%%%%%%%%%%%%%
\textbf{Excited adiabatic state preparation with multi-photon pathways.} 
%%%%%%%%%%%%%%%%%%%%%%%%%%%%%%%%%%
First, we review the original EXASP algorithm introduced in Ref.~\onlinecite{Burton2026} and extend this 
to the case of multiple photons.
ASP exploits the adiabatic theorem to drive a system from an eigenstate of a reference Hamiltonian $\hH_0$ into 
an eigenstate of the target Hamiltonian $\hH_1$ by applying time evolution along a parametrized path $\hH(s)$,
where $s\in[0,1]$ defines the path with $\hH(0) = \hH_0$ and $\hH(1) = \hH_1$.
The full time evolution is discretized into $N$ steps as 
\begin{equation}
\hat{U}(T) \approx \exp(-\I \delta T \hH(s_{N-1})) \dots \exp(-\I \delta T \hH(s_0)) 
\label{eq:exactT}
\end{equation}
for the time step $\delta T = T/N$ with total time $T$, and $s_k = k / N$.
Exact adiabatic evolution is achieved for $T \rightarrow \infty$ and $\delta T \rightarrow 0$, while 
the number of steps $N$ controls the quantum circuit depth.\cite{Farhi2000}

To prepare an excited state, EXASP introduces a fictitious electron--photon coupling 
using the Pauli--Fierz Hamiltonian\cite{SpohnBook} 
\begin{equation}
	\label{eq:PFH}
	\hat{H} = \hat{H}_{\text{e}} + \underbrace{\vphantom{\sqrt{\frac{\omega}{2}}}\omega\,\hat{b}^{\dagger}\hat{b}}_{\hat{H}_{\text{p}}}\underbrace{-\lambda\sqrt{\frac{\omega}{2}}
	(\bm{e}\cdot\hat{\bm{\mu}})\,(\hat{b}^{\dagger}+\hat{b}) + \frac{\lambda^2}{2}(\bm{e}\cdot\hat{\bm{\mu}})^2}_{\hat{H}_{\text{int}}},
\end{equation}
where $\hat{H}_{\text{e}}$ is the electronic Hamiltonian, $\omega$ the photon frequency, $\lambda$ the electron--photon coupling strength, $\bm{e}$ the polarization vector, $\hat{\bm{\mu}}$ the dipole operator, and $\hat{b}^{\dagger}$ ($\hat{b}$) the photon creation (annihilation) operator. 
The final quadratic term is the dipole self-energy, included to keep the Hamiltonian bounded from below.\cite{Rokaj2018}
For $\lambda = 0$, the electronic and photonic degrees of freedom are decoupled such that the eigenstates of $\hH$
are tensor products of an electronic eigenstate $\ket{\psi_i}$ and a photon number state $\ket{n}$.

The key idea in EXASP is to start in the eigenstate $\ket{\psi_0} \otimes \ket{1}$ for $(\omega,\lambda) = (0,0)$
and then employ adiabatic time evolution along a suitable pathway in the $(\omega, \lambda)$-space to drive 
the system into an electronic excited state coupled to the photon vacuum $\ket{\psi_{\text{es}}} \otimes \ket{0}$.\cite{Burton2026}
This adiabatic evolution works by exploiting an avoided crossing between the $\ket{\psi_0} \otimes \ket{1}$ and 
$\ket{\psi_{\text{es}}} \otimes \ket{0}$ diabatic states that occurs at $\omega \approx \Delta E$ for non-zero dipole coupling, 
where $\Delta E$ is the corresponding electronic excitation energy.
In practice, the electronic ground state $\ket{\psi_0}$ can be prepared using a standard ground-state method (e.g., VQE or ASP), 
while the two-level photon mode is represented by a single ancilla qubit.
Since the photon mode is fictitious, $\omega$, $\lambda$, and $\bm{e}$ are free parameters that can be tuned to optimize the adiabatic pathway, defined in our original work as
\begin{equation}
	\label{eq:hyperparameters}
	\omega(s) = \omega_{\max} s
	\quad \text{and} \quad
	\lambda(s) = \lambda_{\max}\sin^3(\pi s),
\end{equation}
with $\omega_{\max}$, $\lambda_{\max}$ set as hyperparameters.
To achieve satisfactory excited state preparation we require $\omega_{\max} \ge \Delta E$, although 
an approximated $\Delta E$ is often sufficient.
Increasing $\lambda_{\max}$ can widen the avoided crossing to minimize non-adiabatic transitions and enable shorter total time evolution $T$.
Since $\lambda(s)$ reaches its maximum at $s=\frac{1}{2}$, the avoided crossing is widest if it 
occurs roughly halfway through the adiabatic evolution, which would require $\omega_{\max} \approx 2 \Delta E$.

While EXASP was originally formulated for a two-level photon mode with a one-qubit encoding,\cite{Burton2026}
preparing a doubly-excited state fundamentally requires two photons because the one-body dipole operator 
$\hat{\bm{\mu}}$  can only connect configurations differing by a single excitation.
To move beyond this limitation, we introduce a two-qubit encoding for the photon mode with the corresponding photon basis
 $\ket{00},\ket{01},\ket{10},\ket{11}$, where the binary label denotes the photon number \mbox{$n=0,1,2,3$}, respectively.
The photonic contributions to the Pauli--Fierz Hamiltonian [Eq.~\eqref{eq:PFH}] then correspond to the full $4\times 4$ representations
\begin{align}
	\label{eq:hubbard_photonic}
	\hH_{\text{p}}=\omega\hat{b}^{\dagger}\hat{b} &=
	\begin{pmatrix}
		0 & 0 & 0 & 0 \\
		0 & \omega & 0 & 0 \\
		0 & 0 & 2\omega & 0 \\
		0 & 0 & 0 & 3\omega
	\end{pmatrix},
    \\
	(\hat{b}^{\dagger} + \hat{b}) &=
	\begin{pmatrix}
		0 & 1 & 0 & 0 \\
		1 & 0 & \sqrt{2} & 0 \\
		0 & \sqrt{2} & 0 & \sqrt{3} \\
		0 & 0 & \sqrt{3} & 0
	\end{pmatrix}.
\end{align}
To implement these matrices for Hamiltonian time evolution on a quantum device, they must be decomposed into Pauli strings.
However,  the $\sqrt{n}$ factors in the \textit{physical} coupling operator $(\hat{b}^{\dagger}+\hat{b})$ lead 
to a less straightforward decomposition than in the one-photon case. 
On the two-qubit photon register, $(\hat{b}^{\dagger}+\hat{b})$ decomposes as
\begin{equation}
	(\hat{b}^{\dagger}+\hat{b}) = \tfrac{1+\sqrt{3}}{2}\,IX + \tfrac{\sqrt{2}}{2}\,XX + \tfrac{1-\sqrt{3}}{2}\,ZX + \tfrac{\sqrt{2}}{2}\,YY,
	\label{eq:pauli_physical}
\end{equation}
requiring four distinct Pauli terms, with irrational coefficients that are not present in the one-photon case. 
Since $(\hat{b}^{\dagger}+\hat{b})$ enters the algorithm as a fictitious tunable coupling, 
its mathematical structure can be simplified without  sacrificing the qualitative behavior of the adiabatic pathway. 
Therefore, we introduce the \emph{artificial} coupling operator $\hat{B}$ with uniform unit couplings between adjacent states as
\begin{equation}
	\hat{B} =
	\begin{pmatrix}
		0 & 1 & 0 & 0 \\
		1 & 0 & 1 & 0 \\
		0 & 1 & 0 & 1 \\
		0 & 0 & 1 & 0
	\end{pmatrix},
	\label{eq:artificial_matrix}
\end{equation}
which leads to the simpler Pauli decomposition as
\begin{equation}
	\hat{B} = IX + \tfrac{1}{2}XX + \tfrac{1}{2}YY.
	\label{eq:pauli_artificial}
\end{equation}
Since each Pauli string term must be implemented as its own sequence of Trotterized two-qubit entangling gates, 
this reduction in the number of terms directly reduces the total circuit depth to create a hardware-efficient alternative for the 
coupling operator, while not adversely affecting the outcome of adiabatic state preparation (\textit{vide infra}).

%%%%%%%%%%%%%%%%%%%%%%%%%%%%%%%%%%%%%%%%%%%%%
% FIGURE 1                                  %
%%%%%%%%%%%%%%%%%%%%%%%%%%%%%%%%%%%%%%%%%%%%%
\begin{figure*}[htb!]
\centering
\includegraphics[width=\linewidth]{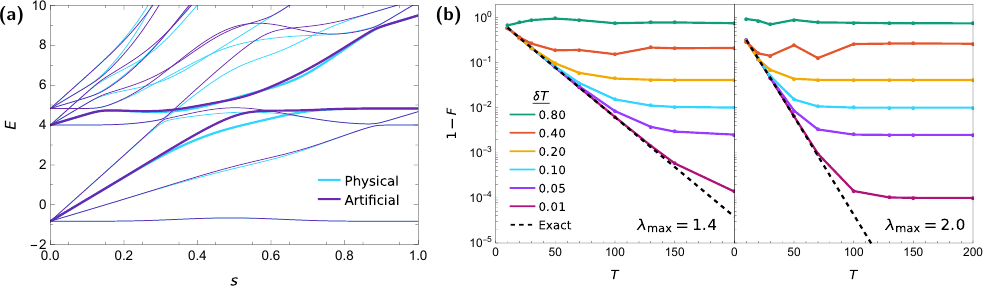}
\caption{(\textbf{a}) Singlet eigenvalues of the electron--photon Hamiltonian along the multi-photon EXASP pathway for the Hubbard dimer ($U =4$, $t= 1$), comparing the physical $\hat{b}^{\dagger}+\hat{b}$ and the artificial $\hat{B}$ coupling operators. Bold lines highlight the states involved in the avoided crossing connecting the ground and doubly-excited states.
(\textbf{b}) Fidelity error for the Trotterized Hamiltonian time evolution step using the artificial coupling with various $\delta T$, and comparing $\lambda_{\max} = 1.4$ or $2.0$.
Faster convergence with respect to $T$ is observed for larger $\lambda_{\max}$ due to the 
wider gap at the avoided crossing.}
\label{fig:figure2}
\end{figure*}
%%%%%%%%%%%%%%%%%%%%%%%%%%%%%%%%%%%%%%%%%%%%%

Using this two-qubit photon encoding, we can then start the EXASP propagation in the $\ket{\psi_0} \otimes \ket{2}$ state
and prepare a double excitation by following the same pathway defined previously.
We expect the system will pass through two avoided crossings, first transitioning to an electronic state coupled to the 
$\ket{1}$ photon state, and then to the doubly-excited state coupled to the photon vacuum $\ket{0}$.
The fidelity of the final state can be increased further by post-selection onto the photon vacuum state.
This approach can be further generalized by increasing the size of the photon register, 
enabling higher-energy excited states to be accessed, although we do not consider such approaches here.

%%%%%%%%%%%%%%%%%%%%%%%%%%%%%%%%%%
\textbf{Illustration for the Hubbard dimer.}
%%%%%%%%%%%%%%%%%%%%%%%%%%%%%%%%%%
We now demonstrate the multi-photon EXASP algorithm using the two-electron Hubbard dimer, which provides
a minimal model of a diatomic molecule.\cite{Hubbard1963}
The electronic Hamiltonian is
\begin{equation}
	\hat{H}_{\text{e}} = -t\sum_{\sigma}
	\qty(\hat{a}^{\dagger}_{L\sigma} \hat{a}_{R \sigma}^{\vphantom{\dagger}} + \hat{a}^{\dagger}_{R\sigma} \hat{a}_{L \sigma}^{\vphantom{\dagger}})
	+ U\sum_p \hat{n}_{p\uparrow}\hat{n}_{p\downarrow},
\end{equation}
where $t$ is the inter-site hopping term and $U$ is the on-site Coulomb repulsion.
Here, $\hat{a}^{\dagger}_{p\sigma}$ ($\hat{a}_{p\sigma}$) creates (annihilates) an electron of spin $\sigma \in \{\uparrow, \downarrow\}$ 
on site $p\in\{L, R\}$ (where $L$ and $R$ denote the left and right sites, respectively) and  $\hat{n}_{p\sigma}=\hat{a}^{\dagger}_{p\sigma}\hat{a}_{p\sigma}^{\vphantom{\dagger}}$ is the number operator.
The competition between delocalization and Coulomb repulsion captures the essential physics of electron correlation, 
making the Hubbard model a standard benchmark for correlated-electron methods.\cite{Arovas2022,Marie2021}
The matrix form of the electronic Hamiltonian $\hat{H}_{\text{e}}$ and dipole operator $\hat{\bm{\mu}}$ in Eq.~\eqref{eq:PFH} 
for an inter-site distance $2d$ is then given by 
\begin{equation}
	\label{eq:hubbard}
	\hat{H}_{\text{e}} =
	\begin{pmatrix}
		U & -t & -t & 0 \\
		-t & 0 & 0 & -t \\
		-t & 0 & 0 & -t \\
		0 & -t & -t & U
	\end{pmatrix},
	\quad
	\hat{\bm{\mu}} =
	\begin{pmatrix}
		2d & 0 & 0 & 0 \\
		0 & 0 & 0 & 0 \\
		0 & 0 & 0 & 0 \\
		0 & 0 & 0 & -2d
	\end{pmatrix},
\end{equation}
where the basis corresponds to the configurations
\begin{equation}
\{\ket{L\bar{L}}, \ket{L\bar{R}}, \ket{R\bar{L}}, \ket{R\bar{R}}\},
\end{equation}
and the absence (presence) of an overbar denotes a spin-up (spin-down) electron. 
In what follows, we assume $d=1$.
A matrix representation of the full Pauli--Fierz Hamiltonian for this system with the artificial coupling operator is given in 
\textcolor{blue}{Supporting Information Section I}.
Crucially, the Hubbard dimer supports both a single and double excitation in the singlet manifold, 
making it a suitable system to test the multi-photon EXASP approach.
We use the natural units for the Hubbard model.

% Description of the pathway
Following the same adiabatic pathway defined in Eq.~\eqref{eq:hyperparameters}, the exact eigenstates of the electron--photon Hamiltonian
are compared for the multi-photon Hubbard system with the physical (blue) and artificial (purple) coupling operators in 
Fig.~\ref{fig:figure2}\textcolor{blue}{a}.
In the small $\omega \approx 0$ regime, coupling an electronic state to the photon state $\ket{n}$ leads to energies that scale 
linearly with respect to $s$ as $E(s) \sim n\, s\, \omega_{\max}$.
This scaling leads to four distinct states emerging from each electronic eigenstate at $s=0$ with gradients
(0, $\omega_{\max}$, $2\omega_{\max}$, $3\omega_{\max}$), resulting in a richer set of avoided crossings that must be navigated
in the multi-photon case compared to the original one-photon approach.
Starting in the $\ket{\psi_0}\otimes\ket{2}$ initial state, we see that the eigenstate is adiabatically connected to 
the final eigenstate $\ket{\psi_2} \otimes \ket{0}$ (bold lines), where $\ket{\psi_2}$ is the doubly-excited second singlet excited state.
While the corresponding avoided crossing is present for both the physical and artificial coupling, 
the gap is visibly smaller for the artificial operator.
Nevertheless, this tighter avoided crossing can be mitigated by longer total time evolution, 
and we expect the advantage of the simpler Pauli operator to be more significant in practice.

% PARAMETER ANALYSIS
We now assess the convergence of the multi-photon time evolution by quantitatively evaluating the 
fidelity of the final state $\ket{\psi(T)}$ at time $T$ compared to the target double excitation
$\ket{\psi_{\text{target}}}$, defined as
\begin{equation}
	\label{eq:fidelity}
	F = \left|\langle \psi_{\text{target}} | \psi(T) \rangle\right|^2,
\end{equation}
and the corresponding fidelity error $(1 -F)$.
In the original one-photon algorithm, the diabatic energy of the initial $\ket{\psi_0} \otimes \ket{1}$ state 
has gradient $\omega_{\max}$, and thus the optimal value of $\omega_{\max} \approx 2\Delta E$ is used such that the
avoided crossing occurs at approximately $s=\tfrac{1}{2}$.
For the two-photon initial state $\ket{\psi_0} \otimes \ket{2}$, the diabatic state has gradient $2\omega_{\max}$, 
and thus positioning the avoided crossing at $s=\tfrac{1}{2}$ requires $\omega_{\max} \approx \Delta E$.
We have assessed the sensitivity of the final-state fidelity with respect to $\omega_{\max}$ and $\lambda_{\max}$
for the Hubbard dimer with $U = 4$, $t=1$, $T=100$, and $\delta T= 0.1$ using exact time evolution 
(\textcolor{blue}{Supporting Information Section II}).
These calculations reveal that the optimal parameters are $(\omega_{\max},\lambda_{\max}) = (5.3,1.4)$ for the 
physical operator with a fidelity error of $10^{-7}$, and $(\omega_{\max},\lambda_{\max}) = (5.3,2.0)$ for the 
artificial operator with a fidelity error of $10^{-4}$.
This analysis is in good agreement with the expected $\omega_{\max}$ value from the exact excitation energy $\Delta E = 5.6569$.
Notably, the residual photon number $\langle \hat{b}^\dagger \hat{b}\rangle \approx 0$ of the final state also reaches its minimum 
value when the final-state fidelity is maximized (\textcolor{blue}{Supporting Information Figure 1}), 
providing a measurable proxy to assess the accuracy of excited state preparation.

% DISCUSSION ON EXPECTED TROTTER EFFECT
Since the Hamiltonian itself is a sum of non-commuting terms, 
implementation on a quantum device requires the unitary evolution on each time step 
\begin{equation}
\hat{U}_k = \exp(-\I \delta T \hat{H}(s_k))
\label{eq:timestep}
\end{equation}
to be approximated through Trotterization, which may introduce additional errors compared to exact time evolution [Eq.~\eqref{eq:exactT}].
While larger $\lambda_{\max}$ increases the gap at the avoided crossing to minimize non-adiabatic transitions, 
it also increases the magnitude of the interacting part of the Hamiltonian $\hat{H}_{\text{int}}$, 
which may in turn create a larger Trotterization error for a fixed time step $\delta T$.
In particular, the dipole self-energy term scales as $\lambda^2$ and, although it is diagonal in this basis, 
it does not commute with all other terms in $\hat{H}_{\text{e}}$ and $\hat{H}_{\text{int}}$.

% NUMERICAL RESULTS
To assess the effect of this error, we compare the final-state fidelity error for $\lambda_{\max}=1.4$ and $\lambda_{\max}=2.0$
(Fig.~\ref{fig:figure2}\textcolor{blue}{b}), corresponding to the optimal values for the physical and artificial operators, respectively.
As expected, the fidelity error improves with increasing $T$ for both exact and Trotterized evolution.
%Under exact time evolution, only the largest step size ($\delta T = 0.8$) shows markedly worse fidelity errors,
%while all other step sizes show almost indistinguishable fidelity error curves (dashed lines in Fig.~\ref{fig:figure2}\textcolor{blue}{b}). 
%In contrast, $\delta T$ has a much more pronounced effect for the Trotterized time evolution 
%(solid curves in Fig.~\ref{fig:figure2}\textcolor{blue}{b}).
The error for Trotterized time evolution increases with larger time steps $\delta T$ and eventually plateaus such that increasing $T$ 
no longer improves the final-state fidelity.
Therefore, high fidelity requires both a sufficiently long $T$ and a sufficiently small $\delta T$ to limit the error from Trotterization.
Notably, comparing $\lambda_{\max} = 1.4$ and $\lambda_{\max} = 2.0$ under Trotterization, we see that the larger coupling 
shows faster convergence of the final-state fidelity with respect to $T$ and little change in the $T \to \infty$ limit.
Since faster convergence with $T$ also results in a shorter quantum circuit, this result suggests that the larger coupling
$\lambda_{\max}=2.0$ is the more practical choice to minimize noise and decoherence on real hardware.

%%%%%%%%%%%%%%%%%%%%%%%%%%%%%%%%%%%%%%%%%%%
\begin{figure*}[htb!]
\centering
\includegraphics[width=\linewidth]{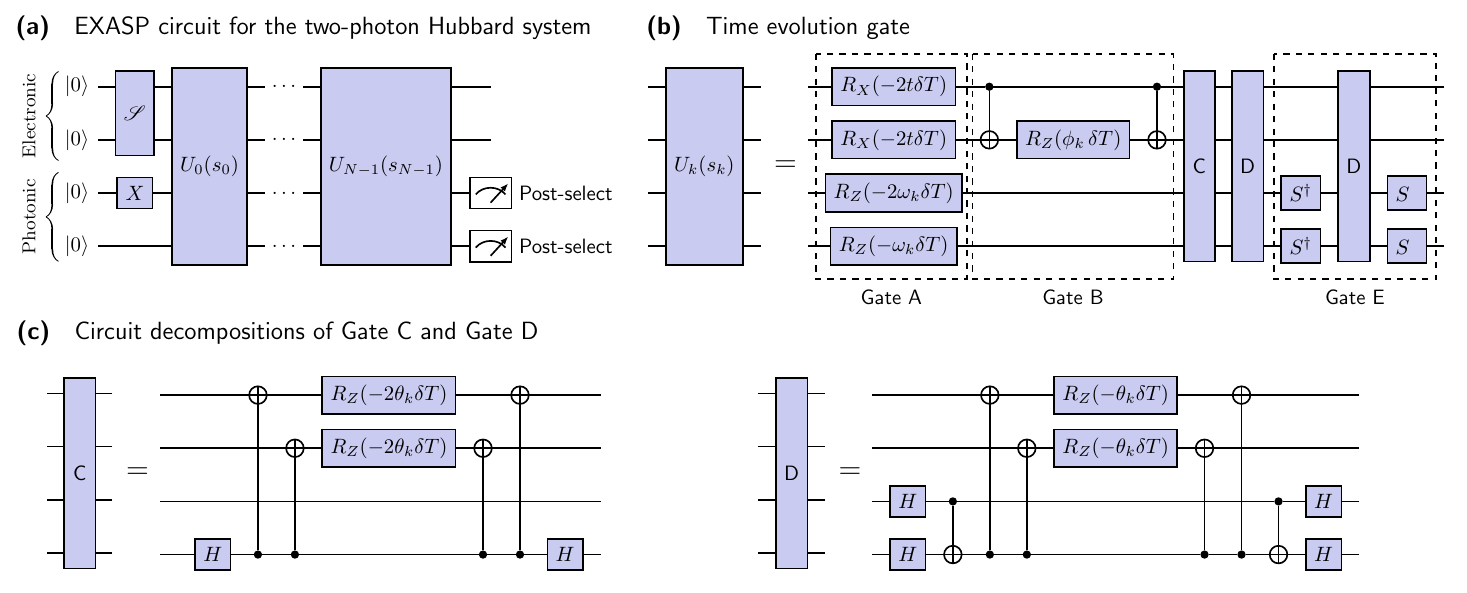}
\caption{(\textbf{a}) Overall circuit for implementing the two-photon EXASP algorithm for the Hubbard dimer, consisting of ground-state preparation $\mathscr{S}$, photon initialization $X$, discretized time-evolution gates $U_k(s_k)$, and final measurement with post-selection on the $\ket{00}$ photon state. 
(\textbf{b}) Circuit decomposition for each time-evolution gate, with gate labels corresponding to Eq.~\eqref{eq:Uk} and
$\phi_k = U + 2d^2 \lambda_k^2$.
(\textbf{c}) Detailed expansion of Gates~C and D with $\theta_k = d\lambda_k\sqrt{\frac{\omega_k}{2}}$.}
\label{fig:figure3}
\end{figure*}
%%%%%%%%%%%%%%%%%%%%%%%%%%%%%%%%%%%%%%%%%%%

%%%%%%%%%%%%%%%%%%%%%%%%%%%%%%%%%%%
\textbf{Implementation on quantum hardware.}
%%%%%%%%%%%%%%%%%%%%%%%%%%%%%%%%%%%
We now consider the implementation of multi-photon EXASP on quantum hardware, 
using the Hubbard dimer as an illustrative example. 
We require each time step in the Hamiltonian evolution [Eq.~\eqref{eq:timestep}] to be
decomposed into Pauli strings that can be implemented as a quantum circuit.
For the Hubbard model, $\hat{H}_{\text{e}}$ and $\hat{\bm{\mu}}$ are defined in Eq.~\eqref{eq:hubbard}, 
and $\hat{H}_{\text{p}}$ is defined in Eq.~\eqref{eq:hubbard_photonic}. 
The interaction term $\hat{H}_{\text{int}}$ takes the form in Eq.~\eqref{eq:PFH} with $(\hat{b}^{\dagger}+\hat{b})$ 
replaced by the artificial operator $\hat{B}$ from Eq.~\eqref{eq:artificial_matrix}. 
These Hamiltonian contributions are decomposed into a sum of Pauli strings as
\begin{align}
	\hat{H}_{\text{e}} &= \frac{U}{2}(IIII + ZZII) - t(IXII + XIII), \label{eq:he} \\
	\hat{H}_{\text{p}} &= \frac{\omega}{2}(3IIII - 2IIZI - IIIZ), \label{eq:hp} \\
	\hat{H}_{\text{int}} &= -\frac{d\lambda}{2}\sqrt{\frac{\omega}{2}} \Big(2IZIX + 2 ZIIX + IZXX \nonumber \\
    &\qquad \qquad \qquad + ZIXX + IZYY + ZIYY \Big) \nonumber
    % (IZ + ZI)	\otimes (2IX + XX + YY) \nonumber
    \\
    &\quad+ d^2\lambda^2(IIII + ZZII), \label{eq:hint}
\end{align}
where the first two qubits (counting from the left) encode the electronic state and 
the second two qubits represent the photon register.
%The full pathway Hamiltonian $\hat{H}(s)$ is given by the sum of these three terms, with $\omega(s)$ and $\lambda(s)$ substituted according to the pathway equations (Eq.~\ref{eq:hyperparameters}).
%which expresses each matrix in a form that can be directly translated into quantum gates:
After applying the Trotter approximation to each individual Hamiltonian contribution, 
we obtain the time evolution step as
\begin{widetext}
\begin{align}
\hat{U}_k &\approx
\underbrace{e^{\I\delta T \tfrac{\theta_k}{2}\,(IZYY + ZIYY)}}_{\text{Gate E}}
\underbrace{e^{\I\delta T \tfrac{\theta_k}{2}\,(IZXX+ZIXX)}}_{\text{Gate D}}
\underbrace{e^{\I\delta T \theta_k\,(IZIX+ZIIX)}}_{\text{Gate C}}
\underbrace{e^{-\I\delta T \tfrac{\phi_k}{2} ZZII}}_{\text{Gate B}}
\underbrace{e^{\I\delta T\,\qty(t\,(IXII + XIII)+\omega_k\,(IIZI+\frac{1}{2}IIIZ))}}_{\text{Gate A}},
\label{eq:Uk}
\end{align}
\end{widetext}
where $\phi_k = U + 2d^2 \lambda_k^2$ and $\theta_k = d\lambda_k\sqrt{\frac{\omega_k}{2}}$,
with $\omega_k = \omega(s_k)$ and $\lambda_k = \lambda(s_k)$.
Here, we have grouped commuting terms together such that some contributions from 
$\hH_{\text{e}}$, $\hH_{\text{p}}$, and $\hH_{\text{int}}$ have been interleaved,
and we have labeled the individual contributions in Eq.~\eqref{eq:Uk} according to their gate decompositions in Fig.~\ref{fig:figure3}.

% GATE DECOMPOSITIONS
To construct the quantum circuit for the Trotterized time evolution gate, we require the gate decomposition for the 
individual unitary transformations $\exp(-\I \alpha P)$ for a given Pauli string $P$ into elementary gates that can be
implemented on a quantum device.
% for the native gate set of
%the chosen quantum device.
%We consider the \texttt{ibm\_kingston} device with the native gate set\cite{ibm_kingston_specs}
%\begin{equation}
%	\{CZ,\; I,\; R_X,\; R_Z,\; R_{ZZ},\; \sqrt{X},\; X\}.
%\end{equation} 
The operators in Gate~A translate directly into the rotation gates $R_X$ and $R_Z$,
which each act non-trivially on only one qubit with appropriate coefficients and can be applied in 
parallel (Gate~A in Fig.~\ref{fig:figure3}).
In contrast, the Pauli string $ZZII$ in Gate~B acts jointly on two qubits and its exponential 
requires the two-qubit $R_{ZZ}$ gate.
We use the identity $\text{CNOT}\,(Z\otimes Z)\,\text{CNOT} = I\otimes Z$ to decompose $R_{ZZ}$ 
into a single  $R_Z$ rotation with angle $\phi_k \delta T$ 
sandwiched between two CNOT gates (Gate~B in Fig.~\ref{fig:figure3}).\cite{NielsenBook}

The remaining Gates~C--E each act non-trivially on three of the four qubits. 
These can be implemented by first transforming any $X$ or $Y$ operator into a $Z$ operator using
the identities $HZH = X$ and $Y = S H Z H S^{\dagger}$
(where $H$ and $S$ are the Hadamard and phase gates, respectively),
and then recursively implementing the residual operators, such as $\exp(\tfrac{\I\delta T \theta_k}{2} IZZZ)$,
using the same CNOT-based construction as the $ZZII$ case.
%Although $H$, $S$ and CNOT are not native to \texttt{ibm\_kingston}, they can be readily handled by 
%the \textsc{Qiskit}\cite{Javadi2024} transpiler at compile time. 
Where possible, terms acting on the same qubits are combined to reduce the overall gate count. 
For example, $\exp(\I \delta T  \theta_k ZIIX)$ and $\exp(\I\delta T  \theta_k IZIX)$ 
both couple to qubit 4 via an $X$ operator such that, if implemented back-to-back, 
the closing $H$ gate of the first term and the opening $H$ gate of the second term cancel 
and the CNOTs commute as they  share a control qubit (Fig.~\ref{fig:figure3},  Gate C).\cite{Cockett2017} 
Simplifications of this type reduce the overall circuit depth and two-qubit gate count.
%while conjugating Gate B with $S^\dagger$ and $S$ gives the corresponding $ZIYY$ and $IZYY$ terms. %Fewer gates generally means less accumulated error, so this is expected to improve overall circuit fidelity.

\begin{figure}[b!]
	\centering
	\includegraphics[width=\linewidth]{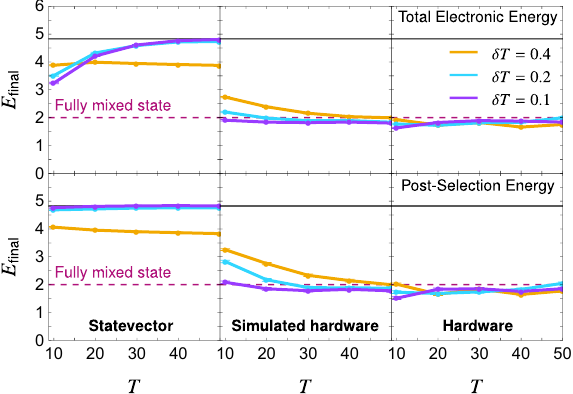}
	\caption{Final electronic energy for the doubly-excited state in the Hubbard dimer prepared using EXASP on the  \texttt{ibm\_kingston} quantum device ($U=4$, $t=1$, $\omega_{\max}=5.3$ and $\lambda_{\max}=2.0$) with and without post-selection onto the $\ket{00}$ photon state.
Idealized statevector results (left) are compared to simulations with the \texttt{ibm\_kingston} noise model (middle) and real hardware runs (right).}
	\label{fig:state_sim_hard_53_20}
\end{figure}

% FULL CIRCUIT DESCRIPTION
The complete two-photon EXASP circuit for the Hubbard dimer  (Fig.~\ref{fig:figure3}\textcolor{blue}{a}) 
begins by initializing the electronic register in the ground state with the gate $\mathscr{S}$ 
(see Ref.~\onlinecite{Burton2026} Supplementary Note 2),
and initializing the photon register in the $n=2$ Fock state.
We prepare the electronic ground state (Gate~$\mathscr{S}$) using the 1-layer tiled Unitary Product State 
\textit{ansatz},\cite{Burton2024b} which is exact for a two-electron two-orbital problem, 
using the parameters obtained previously for the one-photon EXASP case.\cite{Burton2026} 
After the $N=T/\delta T$ time-evolution gates, the electronic Hamiltonian is measured 
and the outcome can be post-selected based on the photonic qubits returning to $\ket{00}$, 
since any residual photon number indicates incomplete excited state preparation.
% IMPLEMENTATION DETAIL
We have tested this implementation on the  IBM \texttt{ibm\_kingston} quantum chip.
Based on the convergence behavior identified earlier, we consider 
$\delta T \in \{0.1, 0.2, 0.4\}$ and $T \in \{10,20,30,40,50\}$  
for the hyperparameters $\omega_{\max}=5.3$ and $\lambda_{\max}=2.0$. 
To understand the errors associated with noise and real quantum hardware, we compare 
exact statevector simulations, noisy simulation using  \texttt{ibm\_kingston}  calibration data, 
and execution on the \texttt{ibm\_kingston} device itself (Fig.~\ref{fig:state_sim_hard_53_20}).

%%%%%%%%%%%%%%%%%%%%%%
%%%%%%%%%%%%%%%%%%%%%%

%%%%%%%%%%%%%%%%%%%%%%
\begin{figure*}[htb!]
\centering
\includegraphics[width=\linewidth]{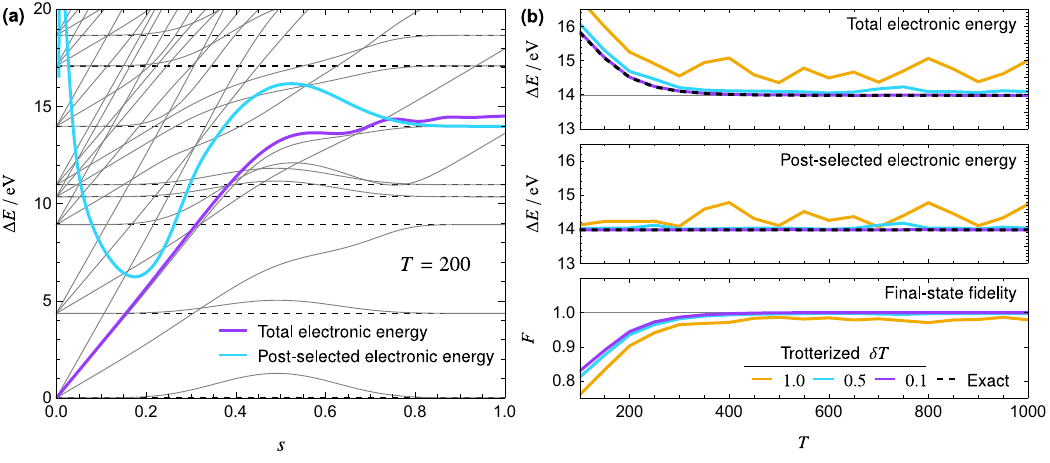}
\caption{(\textbf{a}) Eigenvalues of the electron--photon Hamiltonian for ethene in the (4e,4o) active space (aug-cc-pVDZ) compared to the uncoupled electronic states (black dashed), plotted relative to the uncoupled electronic ground state.
The adiabatic path for exact time evolution ($\delta T=0.1$ and $T=200$) 
illustrates the convergence to the doubly-excited state and the increased accuracy after
post-selection to the $\ket{00}$ photon state.
(\textbf{b}) Convergence of the total and post-selected electronic excitation energy, and the final-state fidelity $F$ 
with respect to $T$ for various $\delta T$ demonstrate accurate preparation of the doubly-excited state for $\delta T \le 0.5$.}
\label{fig:ethene}
\end{figure*}
%%%%%%%%%%%%%%%%%%%%%%

%STATEVECTOR RESULTS
The statevector simulations (left panels in Fig.~\ref{fig:state_sim_hard_53_20}) confirm that
the multi-photon EXASP algorithm successfully converges to the doubly-excited state for increasing total 
time evolution on idealized quantum hardware.
Using the smaller time steps $\delta T =0.1$ and $0.2$, the doubly-excited state energy
($E_2 \approx 4.8284$) is achieved by $T\approx30$ without post-selection, 
and even earlier if post-selection is included. 
In contrast, the largest time step $\delta T = 0.4$ remains inaccurate even with post-selection,
and converges closer to the first excited-state energy ($E_1 \approx 4.0000$).

% NOISE AND HARDWARE
The noisy hardware simulations and calculations on real hardware 
perform poorly for all $T$.
The final measured energy for the noisy simulations is close to the fully mixed state  (middle panels in Fig.~\ref{fig:state_sim_hard_53_20}),
representing maximal decoherence over all four electronic states. 
The marginally higher energy at short $T$ provides a signal of some excited state 
preparation when fewer gates are applied, although the noiseless statevector fidelities have not yet converged for these $T$ values. 
Results from the \texttt{ibm\_kingston} hardware also remain close to the fully mixed state across all the $T$ values 
considered (right panels in Fig.~\ref{fig:state_sim_hard_53_20}).
Consequently, the level of noise on existing quantum hardware is 
too high for current applications of the two-photon EXASP approach.
This result is not surprising since ASP is considered a fault-tolerant quantum algorithm 
due to its dependence on Hamiltonian simulation.
Regardless,  the noiseless statevector results show that the target doubly-excited state can be
prepared with fidelity errors as low as $10^{-7}$, so we are hopeful that this algorithm can be 
implemented using substantially improved hardware and error correction in the future.

%%%%%%%%%%%%%%%%%%%%%%%%
\textbf{Molecular double excitation in ethene.}
%%%%%%%%%%%%%%%%%%%%%%%%
% SETUP THE PROBLEM
Finally, we consider the preparation of the doubly-excited ${(\pi)^2\rightarrow(\pi^*)^2}$ state 
in ethene, which provides an archetype of the double excitations involved
in the photochemistry of polyenes.\cite{Feller2014,Huzinaga1962,Serrano1993,BenNun1998,BenNun2000,Barbatti2004,Saade2024}
We employ the (4e,4o) active space corresponding to the carbon--carbon
$(\sigma,\pi,\pi^*,\sigma^*)$ orbitals obtained from CAS-SCF theory using 
the aug-cc-pVDZ basis set.\cite{Dunning1989,Kendall1992}
In this space, the $(\pi)^2 \rightarrow (\pi^*)^2$ double excitation is the fifth excited
state with $\Delta E = \SI{13.9772}{\eV}$, lying higher in energy than the singlet and triplet
singly-excited states with $\pi \rightarrow \pi^*$ and $\sigma \rightarrow \pi^*$ character.
With the molecule lying in the $yz$ plane and the \ce{C-C} bond aligned with the $y$-axis, 
the $\pi \rightarrow \pi^*$ and  $\sigma \rightarrow \pi^*$ singlet excitations have symmetries $\mathrm{^1B_{2u}}$
and $\mathrm{^1B_{1g}}$, respectively, and the $(\pi)^2 \rightarrow (\pi^*)^2$ double excitation
has symmetry $\mathrm{^1A_{g}}$.
Since the $\sigma \rightarrow \pi^*$ excitation is dipole-forbidden,
we employ a $y$-polarized photon mode such that the EXASP double excitation proceeds via the $\pi \rightarrow \pi^*$ 
intermediate state.
The numerical analysis for this molecular example is presented in atomic units
unless otherwise stated and the artificial coupling operator $\hat{B}$ is used
throughout.

% EXACT COUPLING
We first consider the preparation of the doubly-excited state using exact time evolution (i.e., where each time step is not Trotterized). 
We find that $\omega_{\max} = \Delta E$ and $\lambda_{\max} = 0.2$ provide adequate 
hyperparameters to prepare this state, although these have not been optimized.
Starting in the $\ket{\psi_0}\otimes \ket{2}$ state with total time evolution $T=200$ and time step $\delta T = 0.1$, 
the adiabatic pathway smoothly evolves the system into the doubly-excited electronic state  (Fig.~\ref{fig:ethene}\textcolor{blue}{a}).
Although $T=200$ is insufficient for a high-accuracy estimate of the excited-state energy (purple curve), we choose this 
value to illustrate that post-selection of the final state onto the $\ket{00}$ photon state greatly improves the 
accuracy of the electronic energy estimate (blue curve).
These data confirm that the multi-photon EXASP approach can be successfully  deployed to  prepare a chemically 
relevant doubly-excited state in a molecule, with a more complex Hamiltonian spectrum 
than the Hubbard dimer example considered earlier.

% FIDELITY AND ENERGY
An important consideration for practical calculations is how quickly the final state energy and fidelity
converge with respect to the time step and total evolution time, since these ultimately control the quantum circuit depth.
Numerical simulations with the Trotterized time evolution show rapid convergence to the target excitation energy for
the total electronic energy estimate (Fig.~\ref{fig:ethene}\textcolor{blue}{b}), reaching an error below \SI{0.1}{\eV} by $T=350$ for the smallest time step ${\delta T = 0.1}$.
The intermediate time step ${\delta T = 0.5}$ also converges to around an energy error of \SI{0.1}{\eV}, but the largest time step 
${\delta T = 1.0}$ does not provide sufficiently accurate time propagation to give an accurate final energy estimate.
In contrast, the post-selected electronic energy is accurate to within \SI{0.2}{\eV} for $\delta T = 0.5$ 
and \SI{0.01}{\eV} for $\delta T = 0.1$ across all $T$ considered, demonstrating the advantage of post-selection
for obtaining high-accuracy energy estimates.
The final-state fidelity is also important if multi-photon EXASP is to be used to prepare initial states for subsequent QPE calculations.
For the Trotterized time evolution, we achieve fidelities above 75\% for the doubly-excited state across
all the $\delta T$ and $T$ values considered, which rise to over $95\%$ for $T>300$.
Crucially, these fidelities lie above the $75\%$ threshold that is considered to be sufficient to use
ASP as a precursor to QPE,\cite{SLee2023} demonstrating that multi-photon EXASP can help to advance
quantum algorithms to predict double excitations in molecules.

%%%%%%%%%%%%%%%%%%%%%%%%
\textbf{Conclusions.}
%%%%%%%%%%%%%%%%%%%%%%%%
% THEORY DEVELOPMENT
In this work, we have introduced an adiabatic method to prepare doubly-excited electronic states on a quantum device.
Our approach generalizes the recently proposed excited adiabatic state preparation (EXASP) method\cite{Burton2026} 
by considering an electron--photon coupled Hamiltonian with a four-level photon mode (i.e., up to the $n=3$ photon state).
We showed that this can be achieved using an artificial coupling operator $\hat B$ [Eq.~\eqref{eq:artificial_matrix}]
that reduces the quantum circuit complexity associated with the EXASP time-evolution operator 
while maintaining the avoided crossing between ground and excited states that is necessary for adiabatic state preparation.

% NUMERICAL RESULTS
We have demonstrated this multi-photon EXASP approach on the Hubbard dimer, showing that the $\ket{\psi_0}\otimes\ket{2}$ 
initial state can be successfully evolved into the double excitation. 
Our numerical results show that the final-state fidelity is far more sensitive to errors associated with Trotterizing 
each Hamiltonian evolution step than the exact choice of parameters or coupling operator.
Furthermore, we have demonstrated the preparation of a molecular double excitation in ethene with high final-state fidelity.
However, tests for the Hubbard dimer on the \texttt{ibm\_kingston} device reveal that current hardware noise levels
and decoherence errors are beyond those tolerated by the multi-photon EXASP procedure, even in this simple system. 
We expect the accuracy of hardware runs using this algorithm will improve as quantum devices and error correction
techniques advance in the future.

% OUTLOOK
The multi-photon EXASP approach opens new avenues to simulate and explore molecular excited states using emerging 
quantum algorithms. 
Although we have not shown it here, the artificial coupling operator can be readily extended to an arbitrary number 
of photons, enabling the extension of EXASP to even higher energy levels.
There is still much to explore in terms of the rich eigenstate spectrum of the electron--photon Hamiltonian, 
including how the topology of the avoided crossings changes for different and larger systems, 
and how the adiabatic pathway can be tuned to target different excited states.
Ultimately, this work provides a first step towards extending state preparation algorithms 
for quantum fermionic simulations to doubly-excited states, 
which remain a frontier challenge in traditional quantum chemistry.

%%%%%%%%%%%%%%%%%%%%%%%%%%%%%%%%%%%
\section*{Computational Details}
\label{sec:comp_dets}
%%%%%%%%%%%%%%%%%%%%%%%%%%%%%%%%%%%
Numerical simulations were implemented and performed through the Python-based \textsc{EXASP} codebase\cite{BurtonExaspCode} with an interface to the \textsc{Qiskit}\cite{Javadi2024} statevector simulator. 
Noisy simulations were performed using the \texttt{AerSimulator} in \textsc{Qiskit}, with a noise model generated for the \texttt{ibm\_kingston} quantum chip.
CAS-SCF calculations for the ethene ground state 
in the aug-cc-pVDZ basis set\cite{Dunning1989,Kendall1992} were performed using \textsc{PySCF}\cite{pyscf} and 
interfaced to \textsc{EXASP} via the \textsc{Quantel} software library.\cite{Quantel}
The ethene molecular geometry used for these calculations is provided in \textcolor{blue}{Supporting Information Figure~2}.

All hardware calculations for the Hubbard dimer were performed on \texttt{ibm\_kingston}, a 156-qubit IBM Heron R2 processor, with circuits compiled using built-in transpilation and optimization routines in \textsc{Qiskit}.\cite{Javadi2024}
Since each circuit uses only four qubits, 33 replicas were run in parallel on each execution to maximize usage of the chip and increase the total number of affordable shots. 
For all hardware experiments, each circuit was measured 303 times to give a total of 
9999 shots per hardware run.

%%%%%%%%%%%%%%%%%%%%%%%%
\section*{Data Availability}
%%%%%%%%%%%%%%%%%%%%%%%%
Numerical data supporting the results of this work are available 
in a public repository at \href{https://doi.org/10.5281/zenodo.24664825}{10.5281/zenodo.24664825}.

%%%%%%%%%%%%%%%%%%%%%%%%
\section*{Supporting Information}
%%%%%%%%%%%%%%%%%%%%%%%%

The \textcolor{blue}{Supporting Information} (\textcolor{blue}{PDF}) includes:
the explicit form of the Pauli--Fierz Hamiltonian for the Hubbard dimer with four photon energy levels; analysis of the multi-photon EXASP sensitivity with respect to the hyperparameters for the Hubbard dimer; 
and the molecular structure used for the ethene simulations.

%%%%%%%%%%%%%%%%%%%%%%%%
\section*{Acknowledgements}
%%%%%%%%%%%%%%%%%%%%%%%%
H.G.A.B.\ is a Royal Society University Research Fellow (URF\textbackslash R1\textbackslash 241299) at University College London. 
\mbox{M.-A.F.}\ acknowledges financial support from Downing College, Cambridge through the Kim and Julianna Silverman Research Fellowship.
This project was funded and supported by the UK National Quantum Computing Centre [NQCC200921], which is a UKRI Centre and part of the UK National Quantum Technologies Programme (NQTP).
We acknowledge the use of IBM Quantum services for this work. 
The views expressed are those of the authors, and do not reflect the official policy or
position of IBM or the IBM Quantum team.

%%%%%%%%%%%%%%%%%%%%%%
\bibliography{manuscript}
%%%%%%%%%%%%%%%%%%%%%%

\end{document}